\documentclass[preprint,12pt]{elsarticle}
\PassOptionsToPackage{table,xcdraw,dvipsnames}{xcolor}
\usepackage[T1]{fontenc}
\usepackage[utf8]{inputenc}
\usepackage{lmodern}
\usepackage{amsmath,amssymb,bm}
\usepackage{graphicx,booktabs,array,longtable}
\usepackage{xcolor}
\usepackage{setspace}
\usepackage{microtype}
\usepackage{tabularx}
\usepackage[hyphens]{url}
\usepackage[hidelinks]{hyperref}
\biboptions{numbers,sort&compress}

\AtBeginDocument{\doublespacing}
\journal{Carbon}
\begin{document}
\begin{frontmatter}
\title{Probabilistic inference of air-carbon ablation model parameters using conditional flow matching}
\author[aff1]{Vijay B. Mohan Ramu\corref{cor1}}
\ead{vramu@usc.edu}
\author[aff3]{Caedan Burcham}
\author[aff2]{Aiichiro Nakano}
\author[aff3]{Savio~J.~Poovathingal}
\author[aff1]{Assad A. Oberai\corref{cor1}}
\ead{aoberai@usc.edu}
\cortext[cor1]{Corresponding author.}
\affiliation[aff1]{organization={Department of Aerospace and Mechanical Engineering, University of Southern California},
 city={Los Angeles, CA},postcode={90089},country={USA}}
\affiliation[aff2]{organization={Department of Computer Science, University of Southern California},
 city={Los Angeles, CA},postcode={90089},country={USA}}
\affiliation[aff3]{organization={Department of Mechanical and Aerospace Engineering, University of Kentucky},
city={Lexington, KY},postcode={40506},country={USA}}

\begin{abstract}
Air–carbon ablation models are central to predicting the thermochemical response of carbon-based thermal protection systems during atmospheric entry. Existing finite-rate air–carbon ablation (ACA) models contain numerous reaction-rate parameters calibrated primarily using molecular-beam scattering experiments performed under near-vacuum conditions, introducing uncertainty when extrapolated to practical hypersonic environments. Recent flow-reactor experiments provide complementary measurements of graphite oxidation under higher-pressure conditions. In this work, we leverage a data-driven generative framework to infer 17 ACA parameters from five carbon mass-flux measurements obtained at a total pressure of 2 kPa. A numerical analog of the flow reactor experiments is employed to generate 10,000 synthetic parameter–observation pairs by sampling from the prior distribution of the ACA parameters. These data are used to train a conditional flow matching (CFM) algorithm to approximate the joint posterior distribution of the parameters, enabling quantification of parameter uncertainties and correlations without explicit likelihood evaluations. The inferred parameters indicate a reduction in the total active-site density and preferential suppression of the dissociative adsorption pathway producing strongly bound oxygen. At high temperatures, the calibrated model captures the experimentally observed decline in carbon mass flux, with both withheld measurements falling within the 95\% predictive interval. The inferred parameters also improve high-temperature predictions for independent experiments conducted in pure molecular oxygen at 33 Pa without recalibration. The proposed framework enables systematic refinement of gas–surface chemistry models as experimental measurements across a broader range of operating conditions become available.
\end{abstract}
\begin{keyword}
Gas-surface interactions, ACA model, Bayesian inference, inverse problems, conditional flow matching
\end{keyword}
\end{frontmatter}

\section{Introduction}
\label{sec:intro}

Space capsules, hypersonic aircraft and nuclear fusion reactors
require materials that can withstand extreme thermal loads.
The low density and high-temperature strength of carbon-based
materials make them attractive for thermal protection systems
in aerospace applications~\cite{Harussani2022,uyanna2020thermal}.
During hypersonic flight, aerodynamic heating dissociates oxygen and
nitrogen in the surrounding air. Reactions between these species
and the hot carbon surface remove material through oxidation and
nitridation. Predicting surface recession under conditions of thermal
and chemical nonequilibrium requires finite-rate models of these
gas--surface interactions~\cite{poovathingal2017,
murray2020,murray2015inelastic,poovathingal2016molecular}.

Prata et al.~\cite{prata2022} developed the air--carbon ablation
(ACA) model using molecular-beam measurements of gas--surface
reactions on vitreous carbon. The model describes adsorption,
desorption, recombination and carbon removal through 20 elementary
reactions. It relates the incident species fluxes and surface
temperature to the populations of adsorbed species and the rates
at which gaseous products leave the surface. Applying rate
parameters inferred from molecular-beam experiments to hypersonic
flows requires extrapolation across pressures and gas compositions.
An important question is how well measurements of carbon loss under these conditions represent the underlying surface kinetics.

Zibitsker et al.~\cite{zibitsker2023arcjet} incorporated the ACA
mechanism into a coupled flow and material response model with
additional sublimation reactions. They compared predicted graphite
recession and temperatures with measurements from two NASA Ames
arc-jet tests. Meurisse et al.~\cite{meurisse2024coupled} also compared
ACA oxidation predictions with an alternative surface mechanism in
a flow-tube study. Such comparisons test the combined effects of
transport and chemistry. Agreement in total carbon loss alone leaves
the contributions of individual reactions uncertain~\cite{prata2022}.

The sensitivity of carbon loss to surface kinetics depends on the
oxidation regime. Experiments on graphite show that, as temperature
increases, control can shift from chemical reactions to diffusion
within the pores and ultimately to oxygen transport across the
external boundary layer~\cite{payne2015oxidation,
kane2017understanding,paul2023thermal}. Time-resolved
measurements on carbon fibers also distinguish reaction-limited,
mixed and diffusion-limited regimes~\cite{ringel2025oxidation}.
When oxygen delivery limits oxidation, increasing a surface rate
coefficient may have little effect on the measured mass flux.
Measurements in the reaction-limited regime therefore offer greater
sensitivity to the kinetic parameters. 

In this work, we focus on the oxidation of graphite by molecular oxygen. The carbon mass flux can reach a maximum and then decrease with increasing surface temperature~\cite{Park:1976he,rosner1968graphite,walls1964oxidation}. In the ACA model, dissociative adsorption of O$_2$ produces weakly and strongly bound oxygen. The competition between the pathways that release oxygen and those that form CO and CO$_2$ determines how much carbon the surface loses. This provides a mechanism for reproducing the temperature dependence of carbon mass-flux observed in experiments. 

The flow-reactor experiments of Anderson et al.~\cite{anderson2024} measure carbon mass flux as a function of temperature for graphite exposed to a dilute O$_2$ mixture at 2~kPa. The measured carbon mass flux is observed to decrease above 1673~K, whereas the nominal ACA model coupled to the transport model used here predicts a continued increase. This discrepancy motivates
two questions. 
\begin{itemize}
    \item What parameters governing molecular oxygen reactions must be re-calibrated in order reproduce the observed mass-flux measurements?
    \item Do the inferred parameters improve the predictions at a different pressure and species mixture?
\end{itemize}

Probabilistic inference provides a means of addressing the first question while retaining uncertainty in the predicted carbon loss. A probabilistic approach is necessary because the solution to the inverse problem is likely to be non-unique: the ACA model contains 36 parameters, whereas the mass flux is measured at only seven temperatures. For example, changes in the density of active sites can compensate for changes in the pre-exponential factor associated with dissociative adsorption, thereby producing the same mass loss. Furthermore, the physical transport model is likely to contain errors that are best represented as stochastic perturbations. Finally, the measurements themselves are corrupted by noise, which is also represented using stochastic variables.

Bayesian inference has been used to calibrate chemical kinetic mechanisms from experimental measurements while accounting for parameter uncertainty and correlations~\cite{sargsyan2015statistical,bell2019bayesian}. Kirmanoglu et al.~\cite{kirmanoglu2026} used Bayesian model selection and calibration to assess graphite oxidation mechanisms at 33 and 330~Pa. Related studies on carbon nitridation examined the influence of model-form uncertainty on parameter inference~\cite{delval2022,delval2023}. Conventional Bayesian calibration approaches employ Markov chain Monte Carlo (MCMC) methods to infer the required posterior distributions. However, MCMC methods face significant challenges when the number of parameters to be inferred is large or when the likelihood cannot be explicitly evaluated. Furthermore, some advanced MCMC methods require gradients of the forward-model outputs with respect to the parameters that are inferred~\cite{cranmer2020,baptista2024conditional}. These limitations make MCMC methods impractical for the present problem and motivate our use of conditional flow matching (CFM) instead. CFM approximates the joint posterior distribution of the ACA parameters from simulated parameter--observation pairs~\cite{lipman2023flow,wildberger2023,dasgupta2027conditional}. Once trained, the model can draw posterior samples for new observations at the same experimental conditions without further transport solves or explicit likelihood evaluations. We then propagate the joint samples through the forward model to quantify the uncertainty in the carbon mass flux and validate the distribution of the inferred parameters.

Section~\ref{sec:experiments} describes the measurements and their uncertainties. Sections~\ref{sec:forward_prob} and~\ref{sec:data_gen} present the coupled forward model and the generation of synthetic observations. Section~\ref{sec:CFM} describes posterior inference.
In Sec.~\ref{sec:results}, we examine the inferred reaction coefficients and test predictions against two withheld temperatures at 2~kPa and independent measurements in pure O$_2$ at 33~Pa~\cite{kirmanoglu2026}. Section~\ref{sec:conc} summarizes the findings.

\section{Experimental observations and measurement uncertainty}
\label{sec:experiments}

The experimental observations used to infer the ACA parameters are obtained from the flow-reactor experiments conducted by Anderson et al.~\cite{anderson2024}. A cylindrical graphite sample of length 50~mm and diameter 2.3~mm was resistively heated to prescribed surface temperatures in a gas mixture supplied at 300~K and 2~kPa. The carbon mass flux was determined from the measured mass loss of the graphite sample over a
specified exposure time.

To investigate graphite oxidation by molecular oxygen, we
consider the experimental condition corresponding to inlet
mole fractions of $X_{\mathrm{Ar}}=0.94$, $X_{\mathrm{N_2}}=0.05$, and $X_{\mathrm{O_2}}=0.01$. Carbon mass-flux measurements were obtained at seven surface temperatures ranging from
873 to 2073~K. Five measurements are used for posterior
inference, while those at 1673 and 1873~K are reserved for
validation. Additional experimental measurements \cite{kirmanoglu2026} obtained in pure molecular oxygen at 33~Pa are used to assess the predictive capability of the inferred ACA model beyond the training conditions.

The uncertainty in the measured carbon mass flux arises
from uncertainties in the mass loss, exposed surface area,
and exposure time of the graphite sample~\cite{kirmanoglu2026}.
The carbon mass flux is calculated as
\begin{equation}
    J = \frac{\Delta m}{A\tau},
    \label{eq:mass_flux}
\end{equation}
where $\Delta m$ is the mass loss, $A$ is the exposed
surface area, and $\tau$ is the exposure time. Let
$\epsilon_m$, $\epsilon_A$, and $\epsilon_\tau$ denote
the respective measurement errors. The resulting
uncertain carbon mass flux is expressed as
\begin{equation}
    \widehat{J}
    = J
    \frac{1+\epsilon_m/\Delta m}
    {(1+\epsilon_A/A)(1+\epsilon_\tau/\tau)}.
    \label{eq:mass_flux_uncertainty}
\end{equation}
Measurement errors are modeled as uniformly
distributed random variables with bounds determined by
the corresponding measurement resolutions. Consequently, $\epsilon_m \sim U(-0.17,0.17)$ in $\mathrm{mg}$, $\epsilon_{\tau} \sim U(-1.73,1.73)$ in secs, and $\epsilon_{A} \sim U(-5.1,5.1)$ in $\mathrm{mm^2}$ are considered to sample the respective measurement errors. This uncertainty model is incorporated into the generation of synthetic observations to account for the influence of experimental uncertainties on the inferred ACA parameters and subsequent carbon mass-flux predictions.

\section{Forward transport model}
\label{sec:forward_prob}

Graphite oxidation consumes molecular oxygen and releases CO and CO$_2$ at the surface. The resulting concentration gradients couple the surface reaction rates to gas transport. We extend the zero-dimensional
reactor approach~\cite{chen2020modeling} by coupling the ACA surface chemistry model~\cite{prata2022} to one-dimensional diffusion in the gas.

\subsection{Diffusion--reaction model}
\label{subsec:diffusion}

\begin{figure}[t]
    \centering
    \includegraphics[width=\linewidth]{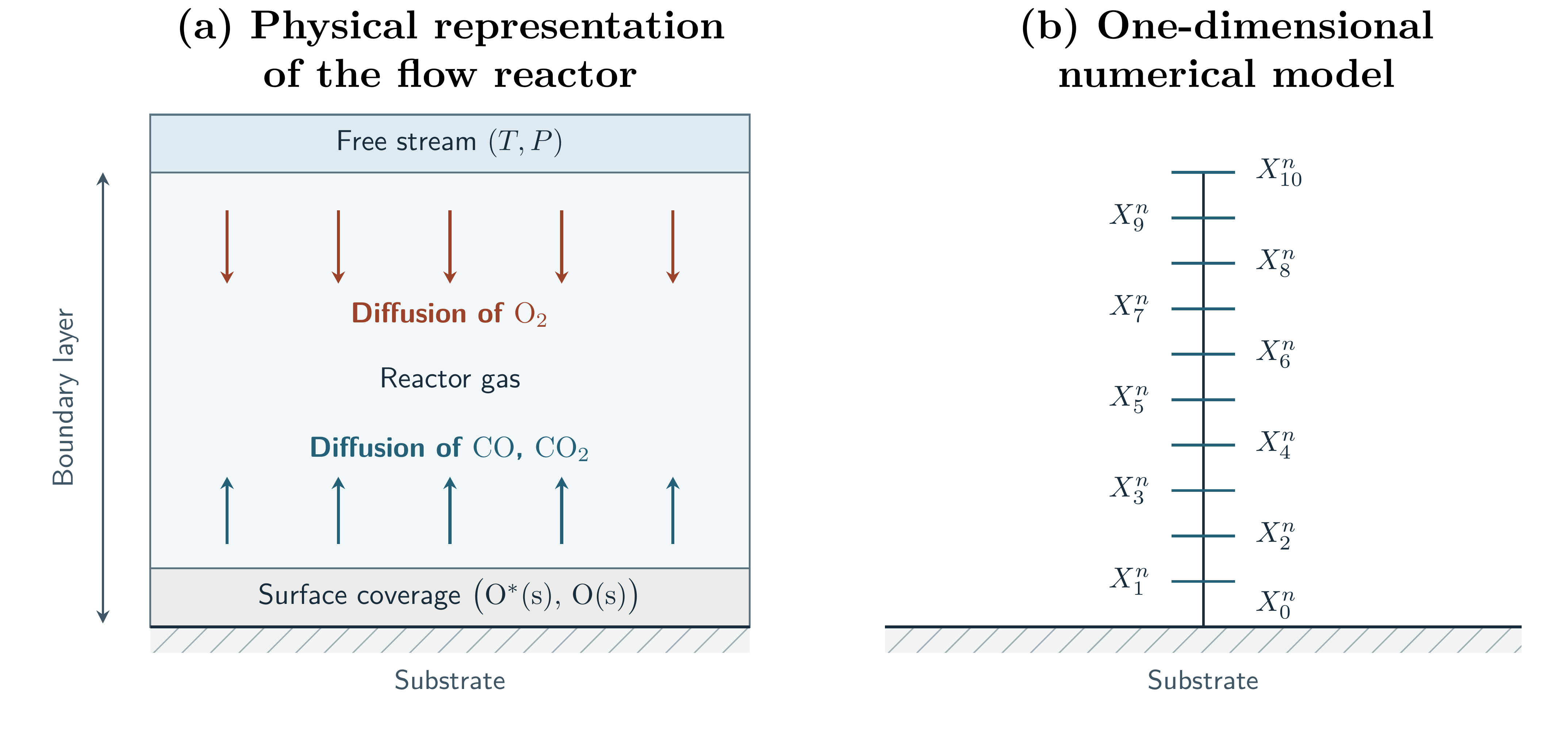}
    \caption{Transport of oxygen and oxidation products near the graphite
    surface and the corresponding finite-difference grid. The wall is at
    node $i=0$. The ghost node at $i=-1$ lies outside the gas domain
    and is omitted from the schematic.}
    \label{fig:isthmus_numeric}
\end{figure}

Let $\zeta$ denote distance from the graphite surface into the gas
(Fig.~\ref{fig:isthmus_numeric}). The wall lies at $\zeta=0$ and the
free stream at $\zeta=L$. We approximate the gas in this layer as
isothermal at the prescribed surface temperature $T_s$ and maintain
the experimental pressure $P$. Neglecting convection and homogeneous
gas-phase reactions, we solve
\begin{equation}
    \frac{\partial X_s}{\partial t}
    = D\frac{\partial^2 X_s}{\partial\zeta^2},
    \qquad 0<\zeta<L,
    \label{eq:diffusion_problem}
\end{equation}
where $X_s$ and $D$ denote the molar concentration of the corresponding species and diffusion coefficient of the mixture. We initialize the gas at the free-stream composition
and hold this composition fixed at the outer boundary,
\begin{equation}
    X_s(\zeta,0)=X_s(L,t)=\frac{PX_{s,\infty}}{RT_s},
    \label{eq:free_stream}
\end{equation}
where $X_{s,\infty}$ is the free-stream mole fraction and $R$ is
the universal gas constant. The total pressure inside the diffusion domain is held constant by 
imposing the constraint $\sum_{s=1}^{N_g} \frac{\partial X_s}{\partial t}=0$, where
$N_g$ is the number of gas species.

Surface chemistry enters through the wall boundary condition.
At each time step, the ACA model evaluates the net molar flux
$\dot{\omega}_s$ from the local gas composition and the surface temperature.
Taking flux into the gas as positive gives
\begin{equation}
    -D\left.\frac{\partial X_s}{\partial\zeta}\right|_{\zeta=0}
    =\dot{\omega}_s .
    \label{eq:wall_flux}
\end{equation}
Thus, oxygen consumption gives a negative wall flux, whereas
CO and CO$_2$ production gives positive fluxes.

We impose this condition using a ghost cell outside the gas domain.
For a uniform grid with spacing $\Delta\zeta$ and a node at the wall
($i=0$), a centered difference across the wall gives
\begin{equation}
    X_{s,-1}^{n}=X_{s,1}^{n}
    +\frac{2\Delta\zeta}{D}\dot{\omega}_s^{n},
    \label{eq:ghost_cell}
\end{equation}
where $n$ denotes the time step. The computational grid consists of 11 physical nodes and one ghost node, with a uniform spacing of \(20~\mu\mathrm{m}\), corresponding to a physical domain length of \(200~\mu\mathrm{m}\) and a time step of $\Delta t = 2\times10^{-9}~\mathrm{s}$. A common diffusion coefficient is employed for all transported species and is recalculated from the local mixture properties as
\begin{equation}
    D = \mathrm{Le}\frac{k_{\mathrm{mix}}}
    {\rho_{\mathrm{mix}}c_{p,\mathrm{mix}}},
    \label{eq:diffusion_coefficient}
\end{equation}
where $\mathrm{Le}=1/8$ is the Lewis number, defined here as
the ratio of mass diffusivity to thermal diffusivity.
The quantities $k_{\mathrm{mix}}$, $\rho_{\mathrm{mix}}$ and
$c_{p,\mathrm{mix}}$ denote the thermal conductivity, density
and specific heat capacity at constant pressure of the gas
mixture, respectively. Steady state is attained when the
Euclidean norm of the change in the O$_2$ molar concentration
vector between successive iterations falls below
$10^{-10}~\mathrm{mol\,m^{-3}}$.

\subsection{Air--carbon ablation model}
\label{subsec:ACA}

The air--carbon ablation (ACA) model of Prata et al.~\cite{prata2022}
provides the species fluxes in Eq.~\eqref{eq:wall_flux}. For the
molecular oxygen experiments, we retain nine of the 20 surface
reactions in Table~\ref{tab:aca-reactions} which reduces the total ACA parameters to be inferred from 36 to 17. These comprise two
dissociative adsorption pathways, two atomic desorption pathways,
two recombination pathways and three carbon oxidation reactions.
We exclude nitridation and reactions initiated by incident atomic
oxygen.

Dissociative adsorption of an O$_2$ molecule occupies two vacant
sites and produces either weakly bound O(s) or strongly bound
O$^*$(s). Conservation of surface sites gives
\begin{equation}
    B = [\mathrm{(s)}]+[\mathrm{O(s)}]+[\mathrm{O^*(s)}],
    \label{eq:active_sites}
\end{equation}
where $B$ is the total active-site density and the brackets denote
the molar densities of vacant and occupied sites
($\mathrm{mol\,m^{-2}}$). Adsorbed oxygen can desorb as O,
recombine to form O$_2$, or react with carbon. Both adsorbed
species contribute to CO formation, whereas only O(s) contributes
to CO$_2$ formation in the reduced mechanism.

At each transport time step, we hold the local gas composition
and surface temperature fixed and integrate the surface species
balances to steady state. The resulting site densities determine
the production fluxes. For example, the molar flux of CO is
\begin{equation}
    \dot{\omega}_{\mathrm{CO}}
    = X_{\mathrm{O_2}}
    \left(
    k_{17}[\mathrm{O(s)}]+k_{20}[\mathrm{O^*(s)}]
    \right),
    \label{eq:prod_rate}
\end{equation}
where the two CO formation coefficients are
\begin{equation}
    k_i = \frac{F_{\mathrm{O_2}}}{B}\,A_i
    \exp\!\left(-\frac{E_i}{T_s}\right),
    \qquad i=17,20.
    \label{eq:reaction_rate}
\end{equation}
Here, $A_i$ is the pre-exponential factor, $E_i$ is the
activation temperature in kelvin, and i represents the 17${^{th}}$ and 20$^{th}$ reaction mechanism in Table \ref{tab:aca-reactions}. $F_{\mathrm{O_2}}$
is one-fourth of the mean thermal speed of molecular oxygen,
given by
\begin{equation}
    F_{\mathrm{O_2}} =
    \frac{1}{4}
    \sqrt{\frac{8k_B T_s}{\pi m_{\mathrm{O_2}}}},
\end{equation}
where $k_B$ is the Boltzmann constant and $m_{\mathrm{O_2}}$
is the mass of an oxygen molecule. The local molar concentration
of molecular oxygen at the wall, $X_{\mathrm{O_2}}$, determines
the incident molar flux through the product
$F_{\mathrm{O_2}}X_{\mathrm{O_2}}$.

The net gas species fluxes update the ghost-cell concentrations
through Eq.~\eqref{eq:ghost_cell}. Once the coupled system reaches
steady state, each mole of CO or CO$_2$ leaving the surface
represents one mole of carbon lost from the graphite. The predicted
carbon mass flux is therefore
\begin{equation}
    J(T_s;\alpha)=M_{\mathrm C}
    \left(\dot{\omega}_{\mathrm{CO}}
    +\dot{\omega}_{\mathrm{CO_2}}\right),
    \label{eq:carbon_mass_flux}
\end{equation}
where $M_{\mathrm C}$ is the molar mass of carbon. This relation connects the 17 parameters $\alpha$ of the reduced mechanism to the mass-flux measurements used for inference.

\section{Data generation and observation operator}
\label{sec:data_gen}

The forward model described in Sec.~\ref{sec:forward_prob}
is employed to generate a synthetic dataset relating the
ACA parameters to carbon mass-flux observations. Of the
36 parameters in the complete ACA model, 17 parameters
associated with the nine reactions retained in this work
are selected for inference. The resulting parameter vector
$\alpha\in\mathbb{R}^{17}$ comprises the total active-site
density, seven pre-exponential factors and nine activation
temperatures.

Prior distributions are assigned to the selected parameters
based on their nominal values~\cite{prata2022}. The activation
temperatures are assigned Gaussian priors centered at their
nominal values, with standard deviations equal to 30\% of
their respective nominal values. The total active-site
density and pre-exponential factors are assigned log-uniform
priors to accommodate variations over several orders of
magnitude. The nominal values and corresponding prior
distributions are summarized in Table~\ref{tab:aca-reactions}.

For each realization of $\alpha$ drawn from the prior
distribution $p(\alpha)$, the forward model is evaluated
under the experimental conditions specified in
Sec.~\ref{sec:experiments} at five surface temperatures,
$T_s\in\{873,1073,1273,1473,2073\}$~K. The resulting
carbon mass fluxes are perturbed according to
Eq.~\eqref{eq:mass_flux_uncertainty} to account for
experimental measurement uncertainties. The observation
operator $\mathcal{H}$ is defined as
\begin{equation}
\begin{aligned}
    y &= \mathcal{H}(\alpha,\epsilon) \\
      &= \left[
      \widehat{J}(T_1;\alpha),\ldots,
      \widehat{J}(T_5;\alpha)
      \right]^{\mathsf{T}},
\end{aligned}
\label{eq:obs_op}
\end{equation}
where $y\in\mathbb{R}^{5}$ is the synthetic observation
vector and $\epsilon$ denotes the measurement errors
introduced in Sec.~\ref{sec:experiments}.

Repeating this procedure generates 10,000
parameter--observation pairs. Since the ACA parameters
and carbon mass fluxes span several orders of magnitude,
both quantities are transformed to logarithmic space.
The resulting dataset is expressed as
\begin{equation}
    \left\{
    \left(\log\alpha^{(i)},\log y^{(i)}\right)
    \right\}_{i=1}^{10000},
    \label{eq:training_data}
\end{equation}
where the log operates on each vector component-wise. 

The dataset provides samples from the joint
distribution $p(\log\alpha,\log y)$. Given the experimental
observation vector $\widehat{y}$, the objective of the
inverse problem is to generate samples from the conditional
posterior distribution
\begin{equation}
    p\left(\log\alpha\mid\log\widehat{y}\right).
    \label{eq:posterior}
\end{equation}
The availability of joint samples enables posterior
inference without explicitly evaluating the likelihood.
In the following section, we employ conditional flow
matching to approximate this distribution.

\section{Conditional flow matching}
\label{sec:CFM}

Conditional flow matching (CFM) is a generative modeling
framework that enables sampling from conditional probability
distributions using samples from the corresponding joint
distribution~\cite{lipman2023flow,albergo2023stochastic,
dasgupta2027conditional}. In the present work, CFM is
employed to approximate the posterior distribution of
ACA parameters conditioned on experimental carbon mass-flux
observations.

For convenience, we introduce the transformed variables
$x=\log\alpha$ and $u=\log y$. The central component of
the CFM framework is a time-dependent velocity field
$v_\theta(x,u,t)$ that transports samples from a standard
normal reference distribution to the conditional posterior
distribution $p(x\mid u)$ through the ordinary differential
equation
\begin{equation}
    \frac{dx(t)}{dt}=v_\theta(x(t),u,t),
    \qquad x(0)=z,
    \label{eq:ode}
\end{equation}
where $z\sim\mathcal{N}(0,\mathbb{I}_{17})$ and
$t\in[0,1]$ denotes the artificial time associated with
the transport process.

The velocity field is parameterized by a feedforward neural
network with a 23-dimensional input $(x,u,t)$ and a
17-dimensional output. The network consists of four hidden
layers, each containing 256 neurons with ReLU activation
functions. For each training pair $(x^{(i)},u^{(i)})$
drawn from the dataset, a linear interpolant
between the reference and target samples is constructed as
\begin{equation}
    x_t^{(i)}=(1-t^{(i)})z^{(i)}
    +t^{(i)}x^{(i)},
    \label{eq:cfm_interpolant}
\end{equation}
where $t^{(i)}\sim\mathcal{U}(0,1)$ and
$z^{(i)}\sim\mathcal{N}(0,\mathbb{I}_{17})$.
The network parameters $\theta$ are obtained by minimizing
the empirical flow-matching loss
\begin{equation}
\begin{aligned}
    \mathcal{L}(\theta)
    =\frac{1}{N}\sum_{i=1}^{N}
    \Big\|&
    v_\theta(x_t^{(i)},u^{(i)},t^{(i)}) \\
    &-(x^{(i)}-z^{(i)})\Big\|_2^2,
\end{aligned}
\label{eq:cfm-loss}
\end{equation}
where $N$ denotes the number of training samples. 

\subsection{Posterior sampling}
\label{subsec:sampling}

Once trained, the velocity network enables posterior
sampling for a given experimental observation vector
$\widehat{y}$ without further evaluations of the forward
model. Independent samples are drawn from the standard
normal reference distribution and transported by
integrating Eq.~\eqref{eq:ode} from $t=0$ to $t=1$,
while holding $u=\log\widehat{y}$, fixed. The integration
is performed using an adaptive fourth- and fifth-order
Runge--Kutta (RK45) method.

The terminal states are transformed back to physical
space to obtain posterior samples of the ACA parameters,
\begin{equation}
    \alpha^{(j)}=\exp\left(x^{(j)}(1)\right),
    \qquad j=1,\ldots,N_s,
    \label{eq:posterior_samples}
\end{equation}
where $\exp$ acts component-wise and $N_s=300$.

The posterior samples are subsequently propagated through
the forward model to quantify the uncertainty in carbon
mass-flux predictions arising from the inferred ACA
parameters. At each surface temperature, the ensemble
mean, standard deviation and the central 95\% interval
are evaluated. The latter is determined from the
2.5th and 97.5th percentiles of the predicted mass fluxes.
Additionally, the forward model is evaluated using the
posterior mean of the ACA parameters to assess the
predictive capability of the calibrated model.

\section{Results and discussion}
\label{sec:results}

\begin{figure}[t]
    \centering
    \includegraphics[width=0.8\linewidth]{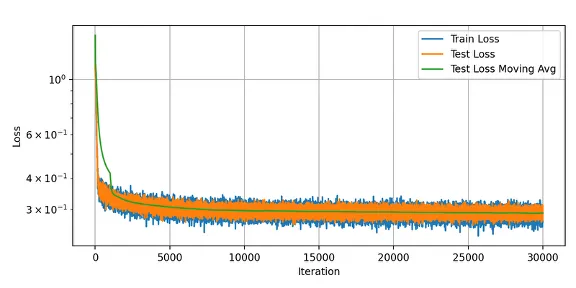}
    \caption{Evolution of the training and test losses
    during conditional flow matching. The moving average of
    the test loss illustrates the convergence of the
    training procedure.}
    \label{fig:cfm_loss}
\end{figure}

Of the 10,000 synthetic parameter--observation pairs generated in Sec.~\ref{sec:data_gen}, 9,000 were used for training and 1,000 for validation. The velocity network was trained for 30,000 iterations with a batch size of 500. Figure~\ref{fig:cfm_loss} shows the evolution of the training and validation losses during the first 30,000 iterations. Both losses decrease rapidly during the initial stages of training and subsequently approach a plateau. The close agreement between the training and validation losses suggests that the network generalizes well to unseen synthetic samples, with no substantial evidence of overfitting. The minimum validation loss was attained at iteration 25,000. Using the corresponding network parameters and the five
experimental mass-flux measurements at 2~kPa, we generated 300 posterior samples by integrating Eq.~\eqref{eq:ode} using an adaptive RK45 solver.

\subsection{Inference of ACA parameters}
\label{subsec:aca_inference}

\begin{figure}[tbp]
\centering
\includegraphics[width=\linewidth,height=0.8\textheight,keepaspectratio]{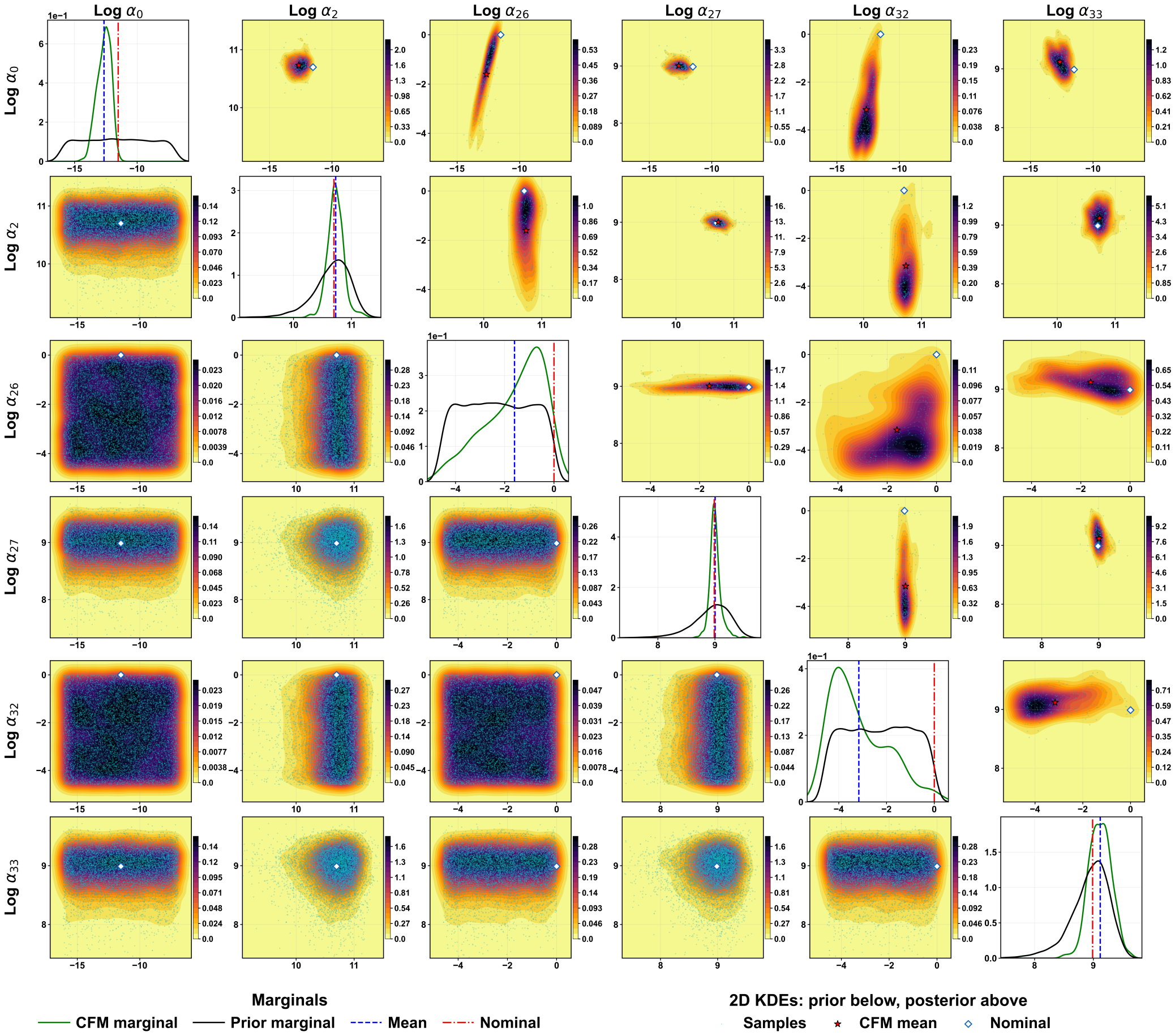}
\caption{Joint densities of six log-transformed ACA parameters. Priors appear below the diagonal and posteriors above it. Diagonal panels compare the marginal densities. Markers indicate nominal values and CFM means.}
\label{fig:joint-parameters}
\end{figure}

We inferred the joint distribution of 17 ACA parameters from five carbon mass-flux measurements. Figure~\ref{fig:joint-parameters} shows the six parameters for which the measurements generate posterior marginals that are significantly different from the prior marginals. Thus, these can be interpreted as the parameters that are best informed by the measurements.  The diagonal panels compare the prior and posterior marginals, while the lower and upper triangles show how the pairwise distributions change after conditioning. For the other eleven parameters, the posterior marginals largely overlap their priors. The measurements therefore constrain some combinations of parameters more closely than individual reaction constants.

Three parameters in Fig.~\ref{fig:joint-parameters} govern the supply of adsorbed oxygen. The total active-site density $\alpha_0 = B$ sets the number of sites per unit area available for occupation. Dissociative adsorption of O$_2$ consumes two vacant sites to form either two weakly bound O(s) atoms or two strongly bound O$^*$(s) atoms. The pre-exponential factors $\alpha_{26}$ and $\alpha_{32}$ govern these two pathways, respectively. The remaining three parameters describe the activation temperatures for these pathways ($\alpha_{27}$ and $\alpha_{33}$) and for atomic desorption from O(s) ($\alpha_2$).

The posterior value for $\alpha_0$ narrows considerably and shifts below its nominal value. The distinction between the total surface area and the surface area available for chemical reactions has long been recognized in carbon oxidation studies~\cite{laine1963importance,lussow1967kinetics}. These studies establish the theoretical limit for $\alpha_0$ that is consistent with the nominal value. However, the reactivity of carbon also depends on the local atomic configuration and the availability of reactive edge sites~\cite{radovic2009active,batchu2021role} which provides a potential reason for the reduction in the value of inferred $\alpha_0$. The narrow band in the joint posterior of $\alpha_0$-$\alpha_{26}$ and $\alpha_0$-$\alpha_{32}$ indicates that larger site densities require larger pre-exponential factors to maintain similar adsorption coefficients. Thus, the experimental data constrain the net effect of the two adsorption pathways rather than the precise values of the pre-exponential factors. Such correlations between kinetic parameters have also been observed in the probabilistic calibration of chemical reaction mechanisms, highlighting the importance of retaining their joint posterior distribution for uncertainty propagation~\cite{prager2013uncertainty,bell2019bayesian}.

Table~\ref{tab:aca-selected-means} shows that the posterior means of 14 parameters lie within 23\% of their nominal values. The largest changes occur in $\alpha_0$, $\alpha_{26}$ and $\alpha_{32}$, which fall to 32.2\%, 20.2\% and 4.25\% of their nominal values, respectively. Because both adsorption coefficients scale as $\alpha_0^{-2}$, the reduction in $\alpha_0$ alone increases each coefficient by a factor of 9.64. This increase more than offsets the decrease in $\alpha_{26}$, but cannot offset the larger decrease in $\alpha_{32}$ combined with the increase in $\alpha_{33}$ from 8000 to 9110~K. The reduction in the inferred adsorption pre-exponential factors ($\alpha_{26}$ and $\alpha_{32}$) can also be interpreted through the underlying surface chemistry of carbon oxidation. Sun et al.~\cite{sun2011surface} identified several oxygen-containing surface configurations, including epoxy, ether, carbonyl and lactone groups, that participate in the formation and desorption of CO and CO$_2$. The relative stability and interconversion of these surface groups influence the availability of adsorbed oxygen for subsequent oxidation reactions. In the ACA model, these intermediate configurations are collectively represented through weakly and strongly bound oxygen species. Consequently, the inferred pre-exponential factors $\alpha_{26}$ and $\alpha_{32}$ may be interpreted as effective parameters that account for the availability of reactive oxygen species and the intermediate surface processes that are unresolved in the ACA model.
\begin{table}[htbp]
\centering
\caption{Nominal values and CFM means for the 17 selected ACA parameters.
Means are evaluated in physical units. Site density is in
$\mathrm{mol\,m^{-2}}$ and activation parameters are in kelvin.}
\label{tab:aca-selected-means}

\small
\singlespacing
\setlength{\tabcolsep}{3.5pt}
\renewcommand{\arraystretch}{1.08}

\begin{tabular}{@{}lrr@{\hspace{15pt}}lrr@{}}
\toprule
\textbf{Parameter} & \textbf{Nominal} & \textbf{CFM mean} &
\textbf{Parameter} & \textbf{Nominal} & \textbf{CFM mean}\\
\midrule

\(\alpha_{0}\)  & \(1.00\times10^{-5}\) & \(3.22\times10^{-6}\) &
\(\alpha_{28}\) & \(1.00\times10^{2}\)  & \(8.41\times10^{1}\)\\

\(\alpha_{2}\)  & \(4.43\times10^{4}\)  & \(4.57\times10^{4}\) &
\(\alpha_{29}\) & \(4.00\times10^{3}\)  & \(3.60\times10^{3}\)\\

\(\alpha_{8}\)  & \(9.65\times10^{4}\)  & \(7.84\times10^{4}\) &
\(\alpha_{30}\) & \(1.00\)              & \(1.13\)\\

\(\alpha_{11}\) & \(1.00\times10^{-3}\) & \(1.23\times10^{-3}\) &
\(\alpha_{31}\) & \(5.00\times10^{2}\)  & \(4.79\times10^{2}\)\\

\(\alpha_{12}\) & \(1.50\times10^{4}\)  & \(1.34\times10^{4}\) &
\(\alpha_{32}\) & \(1.00\)              & \(4.25\times10^{-2}\)\\

\(\alpha_{13}\) & \(1.00\times10^{-5}\) & \(1.04\times10^{-5}\) &
\(\alpha_{33}\) & \(8.00\times10^{3}\)  & \(9.11\times10^{3}\)\\

\(\alpha_{14}\) & \(1.50\times10^{4}\)  & \(1.45\times10^{4}\) &
\(\alpha_{34}\) & \(1.00\times10^{3}\)  & \(8.93\times10^{2}\)\\

\(\alpha_{26}\) & \(1.00\)              & \(2.02\times10^{-1}\) &
\(\alpha_{35}\) & \(4.00\times10^{3}\)  & \(3.93\times10^{3}\)\\

\(\alpha_{27}\) & \(8.00\times10^{3}\)  & \(8.13\times10^{3}\) &
                &                      & \\

\bottomrule
\end{tabular}
\end{table}

Evaluating the rate coefficients at the posterior means gives the ratios in Table~\ref{tab:aca-reactions}. Over 873--2073~K, the adsorption coefficient for O(s) rises to 1.68--1.83 times its nominal value, whereas that for O$^*$(s) falls to 0.115--0.240 times its nominal value. The smaller site density also increases the $\alpha_0^{-1}$ factor in the carbon oxidation coefficients by a factor of 3.11. Including the reaction-specific parameter changes, the coefficients for CO formation from O(s) and O$^*$(s) increase by factors of 3.17--4.13 and 2.87--3.00, respectively. The coefficient for CO$_2$ formation increases by a factor of 3.55--3.59.

Recombination competes with carbon oxidation by returning adsorbed oxygen to the gas as O$_2$. Its coefficients increase by factors of 2.33--3.25 for O(s) and 4.69--13.5 for O$^*$(s). For atomic desorption, the corresponding ratios for O(s) and O$^*$(s) are 0.608--1.56 and $1.92\times10^4$--$3.14\times10^9$, respectively. The largest ratio occurs at 873~K, where even the reduced activation temperature of 78,400~K gives an Arrhenius factor of only $10^{-39}$ for O$^*$(s) desorption. The large relative increase in O$^*$(s) desorption is therefore unlikely to influence carbon loss appreciably at this temperature.

The distinction between a rate coefficient and a reaction rate is particularly important for CO formation. At fixed local gas composition and surface densities, the larger oxidation coefficients would increase carbon loss. However, slower replenishment of O$^*$(s) and faster recombination can reduce its surface density, limiting the oxygen available for CO formation.

\par
\begingroup
\singlespacing
\fontsize{9.2}{11.1}\selectfont
\setlength{\tabcolsep}{3pt}
\renewcommand{\arraystretch}{1.05}

\setlength{\LTpre}{4pt}
\setlength{\LTpost}{4pt}
\setlength{\LTcapwidth}{\textwidth}

\newcommand{\ACAreaction}[2]{%
    \specialrule{0.35pt}{0.5pt}{0.5pt}
    \multicolumn{4}{@{}l@{}}{%
        \textbf{R#1.}\quad \(#2\)}\\*
}
\begin{longtable}{@{}
 >{\centering\arraybackslash}p{\dimexpr0.291\textwidth-4.5pt\relax}
 >{\centering\arraybackslash}p{\dimexpr0.275\textwidth-4.5pt\relax}
 >{\raggedright\arraybackslash}p{\dimexpr0.28\textwidth-4.5pt\relax}
 >{\centering\arraybackslash}p{\dimexpr0.154\textwidth-4.5pt\relax}@{}}

\caption{ACA reactions, nominal and parameterized rate coefficients,
prior distributions for the 17 parameters selected for inference,
and CFM-to-nominal rate coefficient ratios.
Parameter numbering starts at zero.}
\label{tab:aca-reactions}\\

\multicolumn{4}{@{}p{\textwidth}@{}}{\centering
\(\displaystyle \frac{k_{\mathrm{CFM}}(T)}{k_{\mathrm{nom}}(T)}
=
\left(\frac{B_{\mathrm{nom}}}{\overline B}\right)^p
\frac{\overline A}{A_{\mathrm{nom}}}
\exp\!\left(\frac{E_{\mathrm{nom}}-\overline E}{T}\right).\)}\\[6pt]

\toprule
\textbf{Nominal rate coefficient} &
\textbf{Parameterized rate coefficient} &
\textbf{Prior / inference status} &
\(\boldsymbol{k_{\mathrm{CFM}}/k_{\mathrm{nom}}}\)\\
\midrule
\endfirsthead

\multicolumn{4}{@{}l}{\textit{Table \thetable\ (continued)}}\\[2pt]
\toprule
\textbf{Nominal rate coefficient} &
\textbf{Parameterized rate coefficient} &
\textbf{Prior / inference status} &
\(\boldsymbol{k_{\mathrm{CFM}}/k_{\mathrm{nom}}}\)\\
\midrule
\endhead

\midrule
\multicolumn{4}{r@{}}{\textit{Continued on the next page}}\\
\endfoot

\bottomrule
\endlastfoot

\multicolumn{2}{@{}l}{Total site-density parameter, \(B=\alpha_0\)}
& \(\alpha_0\sim\mathcal{U}_{\log}(10^{-7},10^{-3})\)
& ---\\[3pt]

\ACAreaction{1}{
\mathrm{O}+\mathrm{(s)}\to\mathrm{O(s)}
}
\(0.3\,F_{\mathrm O}/B\) &
\(\alpha_1 F_{\mathrm O}/\alpha_0\) &
Excluded &
---\\[2pt]

\ACAreaction{2}{
\mathrm{O(s)}\to\mathrm{O}+\mathrm{(s)}
}
\(\dfrac{2\pi m_{\mathrm O}k_B^2T^2}{A_vBh^3}e^{-44277/T}\) &
\(\dfrac{2\pi m_{\mathrm O}k_B^2T^2}{A_v\alpha_0h^3}e^{-\alpha_2/T}\) &
\(\alpha_{2}\sim\mathcal{N}(44277,13284^2)\) &
\(0.608\text{--}1.56\)\\[2pt]

\ACAreaction{3}{
\mathrm{O}+\mathrm{O(s)}+\mathrm{C(b)}
\to\mathrm{CO}+\mathrm{O}+\mathrm{(s)}
}
\(\dfrac{F_{\mathrm O}}{B}100e^{-4000/T}\) &
\(\dfrac{F_{\mathrm O}}{\alpha_0}\alpha_3e^{-\alpha_4/T}\) &
Excluded &
---\\[2pt]

\ACAreaction{4}{
\mathrm{O}+\mathrm{O(s)}+\mathrm{C(b)}
\to\mathrm{CO_2}+\mathrm{(s)}
}
\(\dfrac{F_{\mathrm O}}{B}e^{-500/T}\) &
\(\dfrac{F_{\mathrm O}}{\alpha_0}\alpha_5e^{-\alpha_6/T}\) &
Excluded &
---\\[2pt]

\ACAreaction{5}{
\mathrm{O}+\mathrm{(s)}\to\mathrm{O^*(s)}
}
\(0.7\,F_{\mathrm O}/B\) &
\(\alpha_7 F_{\mathrm O}/\alpha_0\) &
Excluded &
---\\[2pt]

\ACAreaction{6}{
\mathrm{O^*(s)}\to\mathrm{O}+\mathrm{(s)}
}
\(\dfrac{2\pi m_{\mathrm O}k_B^2T^2}{A_vBh^3}e^{-96500/T}\) &
\(\dfrac{2\pi m_{\mathrm O}k_B^2T^2}{A_v\alpha_0h^3}e^{-\alpha_8/T}\) &
\(\alpha_{8}\sim\mathcal{N}(96500,28950^2)\) &
\(1.92\times10^4\)\newline
\(\text{--}3.14\times10^9\)\\[2pt]

\ACAreaction{7}{
\mathrm{O}+\mathrm{O^*(s)}+\mathrm{C(b)}
\to\mathrm{CO}+\mathrm{O}+\mathrm{(s)}
}
\(\dfrac{F_{\mathrm O}}{B}1000e^{-4000/T}\) &
\(\dfrac{F_{\mathrm O}}{\alpha_0}\alpha_9e^{-\alpha_{10}/T}\) &
Excluded &
---\\[2pt]

\ACAreaction{8}{
\mathrm{O^*(s)}+\mathrm{O^*(s)}
\to\mathrm{O_2}+2\mathrm{(s)}
}
\(\dfrac{\sqrt{A_v}}{\sqrt B}F_{\mathrm O,2D}10^{-3}e^{-15000/T}\) &
\(\dfrac{\sqrt{A_v}}{\sqrt{\alpha_0}}F_{\mathrm O,2D}
\alpha_{11}e^{-\alpha_{12}/T}\) &
\(\alpha_{11}\sim\mathcal{U}_{\log}(10^{-5},0.1)\)\newline
\(\alpha_{12}\sim\mathcal{N}(15000,4500^2)\) &
\(4.69\text{--}13.5\)\\[2pt]

\ACAreaction{9}{
\mathrm{O(s)}+\mathrm{O(s)}
\to\mathrm{O_2}+2\mathrm{(s)}
}
\(\dfrac{\sqrt{A_v}}{\sqrt B}F_{\mathrm O,2D}
\times5\times10^{-5}e^{-15000/T}\) &
\(\dfrac{\sqrt{A_v}}{\sqrt{\alpha_0}}F_{\mathrm O,2D}\times 5 \times
\alpha_{13}e^{-\alpha_{14}/T}\) &
\(\alpha_{13}\sim\mathcal{U}_{\log}(10^{-7},10^{-3})\)\newline
\(\alpha_{14}\sim\mathcal{N}(15000,4500^2)\) &
\(2.33\text{--}3.25\)\\[2pt]

\ACAreaction{10}{
\mathrm{N}+\mathrm{(s)}\to\mathrm{N(s)}
}
\(\dfrac{F_{\mathrm N}}{B}e^{-2500/T}\) &
\(\dfrac{F_{\mathrm N}}{\alpha_0}\alpha_{15}e^{-\alpha_{16}/T}\) &
Excluded &
---\\[2pt]

\ACAreaction{11}{
\mathrm{N(s)}\to\mathrm{N}+\mathrm{(s)}
}
\(\dfrac{2\pi m_{\mathrm N}k_B^2T^2}{A_vBh^3}e^{-73971/T}\) &
\(\dfrac{2\pi m_{\mathrm N}k_B^2T^2}{A_v\alpha_0h^3}
e^{-\alpha_{17}/T}\) &
Excluded &
---\\[2pt]

\ACAreaction{12}{
\mathrm{N}+\mathrm{N(s)}+\mathrm{C(b)}
\to\mathrm{CN}+\mathrm{N}+\mathrm{(s)}
}
\(\dfrac{F_{\mathrm N}}{B}1.5e^{-7000/T}\) &
\(\dfrac{F_{\mathrm N}}{\alpha_0}\alpha_{18}e^{-\alpha_{19}/T}\) &
Excluded &
---\\[2pt]

\ACAreaction{13}{
\mathrm{N}+\mathrm{N(s)}
\to\mathrm{N_2}+\mathrm{(s)}
}
\(\dfrac{F_{\mathrm N}}{B}0.5e^{-2000/T}\) &
\(\dfrac{F_{\mathrm N}}{\alpha_0}\alpha_{20}e^{-\alpha_{21}/T}\) &
Excluded &
---\\[2pt]

\ACAreaction{14}{
\mathrm{N(s)}+\mathrm{N(s)}
\to\mathrm{N_2}+2\mathrm{(s)}
}
\(\dfrac{\sqrt{A_v}}{\sqrt B}F_{\mathrm N,2D}0.1e^{-21000/T}\) &
\(\dfrac{\sqrt{A_v}}{\sqrt{\alpha_0}}F_{\mathrm N,2D}
\alpha_{22}e^{-\alpha_{23}/T}\) &
Excluded &
---\\[2pt]

\ACAreaction{15}{
\mathrm{N(s)}+\mathrm{C(b)}
\to\mathrm{CN}+\mathrm{(s)}
}
\(10^8e^{-20676/T}\) &
\(\alpha_{24}e^{-\alpha_{25}/T}\) &
Excluded &
---\\[2pt]

\ACAreaction{16}{
\mathrm{O_2}+2\mathrm{(s)}
\to2\mathrm{O(s)}
}
\(\dfrac{F_{\mathrm{O_2}}}{B^2}e^{-8000/T}\) &
\(\dfrac{F_{\mathrm{O_2}}}{\alpha_0^2}
\alpha_{26}e^{-\alpha_{27}/T}\) &
\(\alpha_{26}\sim\mathcal{U}_{\log}(0.01,1)\)\newline
\(\alpha_{27}\sim\mathcal{N}(8000,2400^2)\) &
\(1.68\text{--}1.83\)\\[2pt]

\ACAreaction{17}{
\mathrm{O_2}+\mathrm{O(s)}+\mathrm{C(b)}
\to\mathrm{CO}+\mathrm{O_2}+\mathrm{(s)}
}
\(\dfrac{F_{\mathrm{O_2}}}{B}100e^{-4000/T}\) &
\(\dfrac{F_{\mathrm{O_2}}}{\alpha_0}
\alpha_{28}e^{-\alpha_{29}/T}\) &
\(\alpha_{28}\sim\mathcal{U}_{\log}(1,10000)\)\newline
\(\alpha_{29}\sim\mathcal{N}(4000,1200^2)\) &
\(3.17\text{--}4.13\)\\[2pt]

\ACAreaction{18}{
\mathrm{O_2}+\mathrm{O(s)}+\mathrm{C(b)}
\to\mathrm{CO_2}+\mathrm{O}+\mathrm{(s)}
}
\(\dfrac{F_{\mathrm{O_2}}}{B}e^{-500/T}\) &
\(\dfrac{F_{\mathrm{O_2}}}{\alpha_0}
\alpha_{30}e^{-\alpha_{31}/T}\) &
\(\alpha_{30}\sim\mathcal{U}_{\log}(0.01,100)\)\newline
\(\alpha_{31}\sim\mathcal{N}(500,150^2)\) &
\(3.55\text{--}3.59\)\\[2pt]

\ACAreaction{19}{
\mathrm{O_2}+2\mathrm{(s)}
\to2\mathrm{O^*(s)}
}
\(\dfrac{F_{\mathrm{O_2}}}{B^2}e^{-8000/T}\) &
\(\dfrac{F_{\mathrm{O_2}}}{\alpha_0^2}
\alpha_{32}e^{-\alpha_{33}/T}\) &
\(\alpha_{32}\sim\mathcal{U}_{\log}(0.01,1)\)\newline
\(\alpha_{33}\sim\mathcal{N}(8000,2400^2)\) &
\(0.115\text{--}0.240\)\\[2pt]

\ACAreaction{20}{
\mathrm{O_2}+\mathrm{O^*(s)}+\mathrm{C(b)}
\to\mathrm{CO}+\mathrm{O_2}+\mathrm{(s)}
}
\(\dfrac{F_{\mathrm{O_2}}}{B}1000e^{-4000/T}\) &
\(\dfrac{F_{\mathrm{O_2}}}{\alpha_0}
\alpha_{34}e^{-\alpha_{35}/T}\) &
\(\alpha_{34}\sim\mathcal{U}_{\log}(10,100000)\)\newline
\(\alpha_{35}\sim\mathcal{N}(4000,1200^2)\) &
\(2.87\text{--}3.00\)\\[2pt]

\end{longtable}

\noindent\textit{Notes.}
\(\mathcal{U}_{\log}(a,b)\) denotes a distribution uniform in
\(\log\alpha\) between \(\log a\) and \(\log b\).
\(\mathcal{N}(\mu,\sigma^2)\) denotes a Gaussian with mean \(\mu\) and
standard deviation \(\sigma\). The symbols \(\mathrm{(s)}\) and \(\mathrm{C(b)}\) denote a vacant
surface site and bulk carbon, respectively. The quantities $F_s$ denote one-fourth of the mean thermal speed of gas-phase species $s$, while $F_{s,2D}$ denotes the mean thermal speed of mobile adsorbed species on the surface. The incident molar flux is given by $F_sX_s$. Here, $A_v$ is Avogadro's constant, $k_B$ is the Boltzmann constant, $h$ is Planck's constant, and $m_s$ is the mass
of an individual particle of species $s$.

\textit{Excluded} marks reactions omitted from the reduced mechanism.
The shared parameter \(\alpha_0\) is inferred and enters all rate
coefficients containing \(B\). The ratio uses the CFM posterior means in
Table~\ref{tab:aca-selected-means}, denoted by overbars. In the expression
above, \(p\) is the power of \(B\) in the rate coefficient denominator,
\(A\) is the pre-exponential parameter, and \(E\) is the activation
parameter in kelvin. The factor \(\overline A/A_{\mathrm{nom}}\) is unity
when a reaction has no inferred pre-exponential parameter. Both
coefficients are evaluated at the same surface temperature \(T\), with
other inputs held fixed. The last column gives the minimum and maximum
ratio over \(873\text{--}2073\,\mathrm{K}\).
The selected indices are
\(0,2,8,11,12,13,14,26,27,28,29,30,31,32,33,34,35\).

\par
\endgroup

\subsection{Carbon mass flux predictions conditioned on experimental observations}
\label{subsec:mass_flux_predict}

\begin{figure}[t]
\centering
\includegraphics[width=0.88\linewidth,height=0.68\textheight,keepaspectratio]{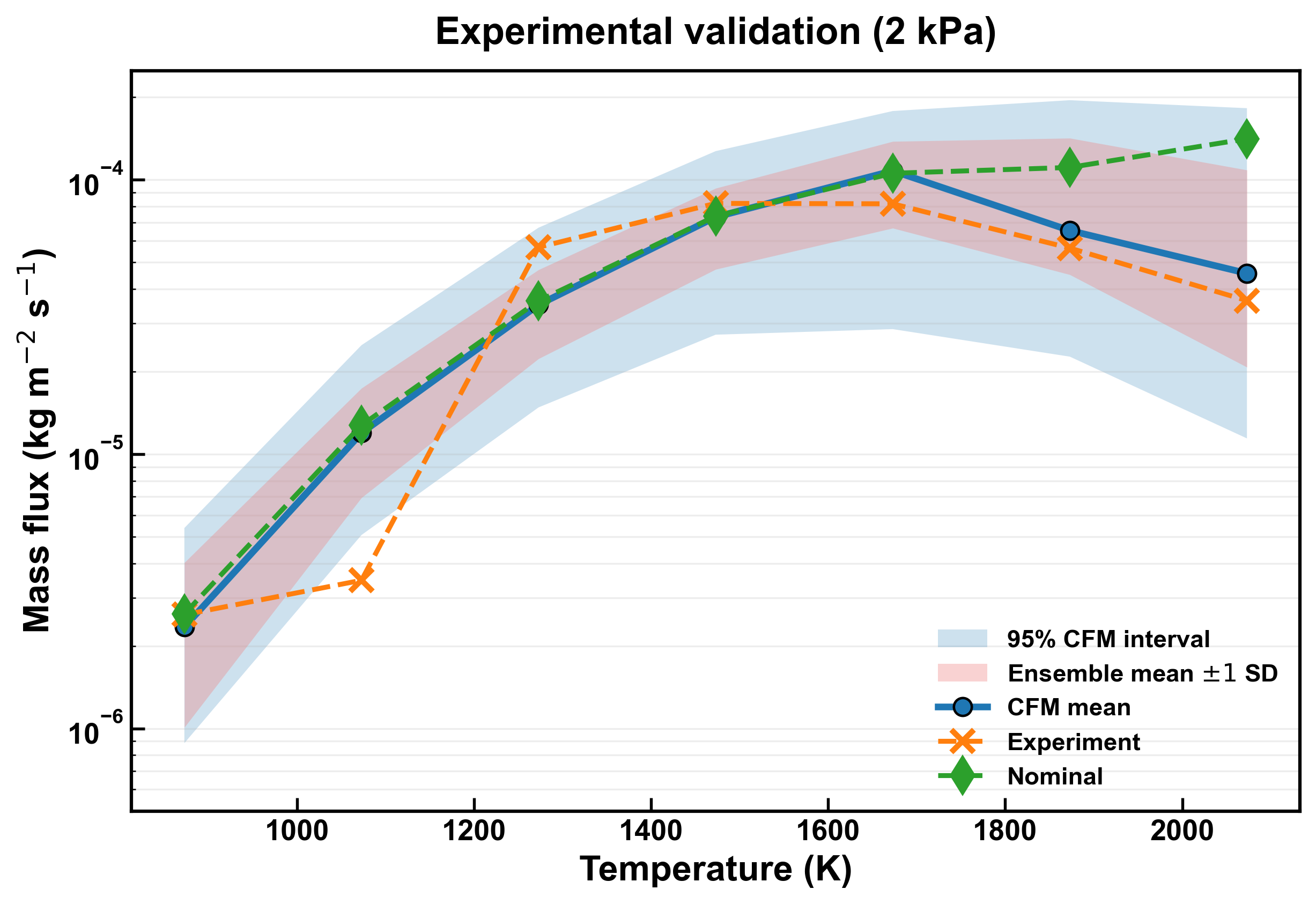}
\caption{Carbon mass flux versus temperature at 2~kPa. The CFM mean curve uses the posterior mean parameters. Blue shading spans the pointwise 2.5th to 97.5th percentiles of the simulated fluxes. Pink shading shows the ensemble mean $\pm$ one standard deviation.}
\label{fig:calibration}
\end{figure}

At 2~kPa, the measured carbon mass flux rises sharply from 1073 to 1473~K, remains nearly constant up to 1673~K, and then decreases~\cite{anderson2024}. Similar trends have been reported for graphite oxidation by molecular oxygen~\cite{Park:1976he,rosner1968graphite}. The nominal model predicts a continued increase, whereas the calibrated model captures the high-temperature decline (Fig.~\ref{fig:calibration}).

Between 1673 and 2073~K, the predicted flux at the posterior mean parameters falls by approximately half. This decline is consistent with reduced availability of strongly bound oxygen at high temperatures~\cite{prata2022}. As Eq.~\eqref{eq:prod_rate} shows, a sufficiently large decrease in O$^*$(s) density can outweigh the increase in its CO formation coefficient. A reduction in surface oxygen coverage at elevated temperatures has also been identified as a mechanism suppressing graphite oxidation in molecular-beam 
experiments~\cite{murray2018dynamics}.

The measurements at 1473 and 2073~K were used to infer the parameters, whereas those at 1673 and 1873~K were withheld. The calibrated model slightly overpredicts the flux at 1673~K but captures the subsequent decrease at 1873~K. The central 95\% interval from the 300 simulations contains both withheld measurements and four of the five calibration measurements.

\begin{figure}[t]
\centering
\includegraphics[width=0.88\linewidth,height=0.68\textheight,keepaspectratio]{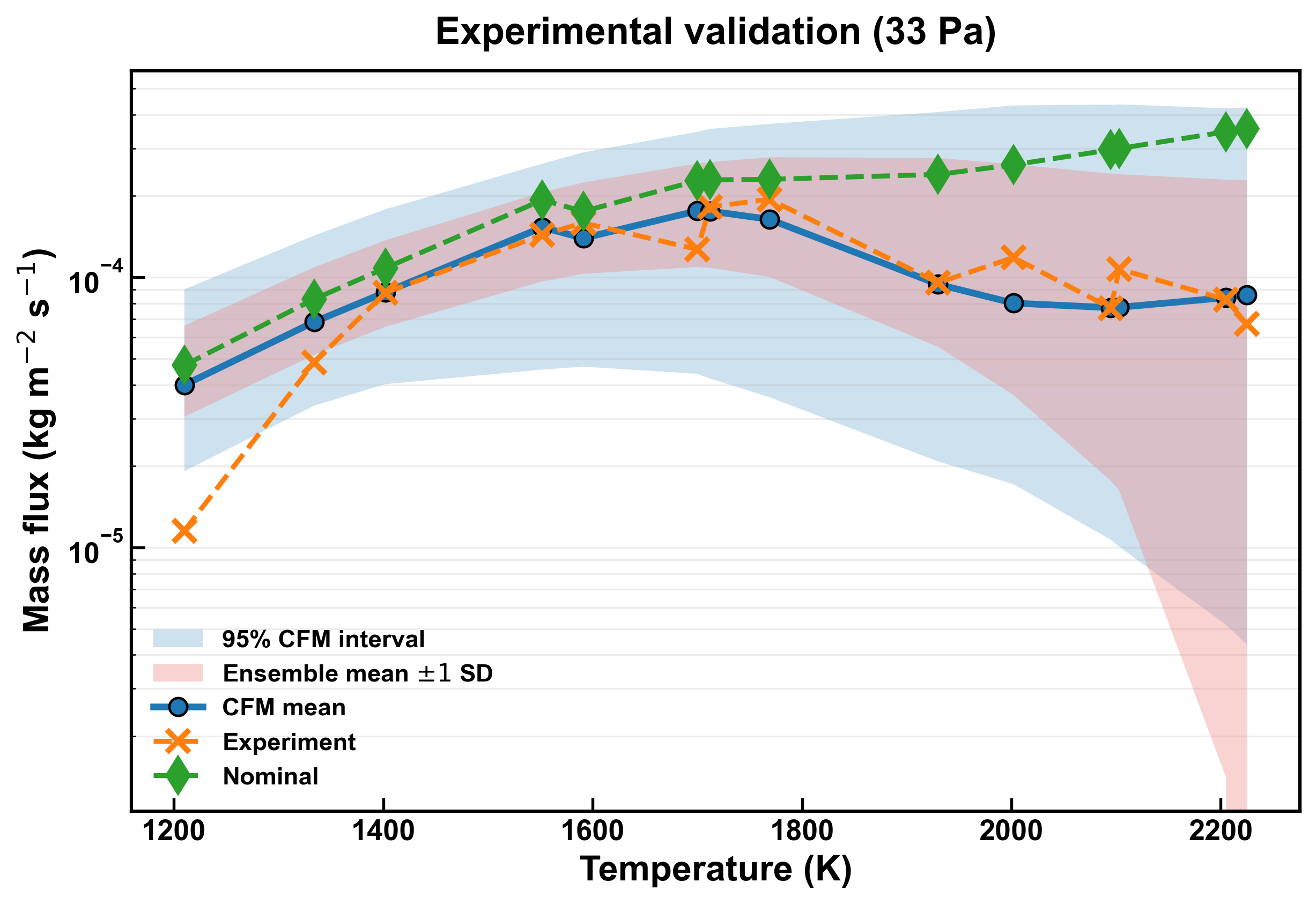}
\caption{Carbon mass flux in pure O$_2$ at 33~Pa predicted using the nominal ACA parameters and those inferred at 2~kPa. Shading follows Fig.~\ref{fig:calibration}.}
\label{fig:transfer}
\end{figure}

Figure~\ref{fig:transfer} tests the calibrated model under conditions outside the training data. All training simulations used a total pressure of 2~kPa and a mixture of 1\% O$_2$, 5\% N$_2$ and 94\% Ar by mole. The independent experiment used pure O$_2$ at 33~Pa, a roughly 60-fold reduction in total pressure but an increase in inlet oxygen partial pressure from 20 to 33~Pa. Without recalibration, the model captures the decrease in flux above approximately 1800~K, where the nominal model predicts a continued increase.

At both pressures, the model overpredicts carbon loss in the low-temperature range. The measurements at 1073~K in the 2~kPa mixture and near 1210~K in pure O$_2$ at 33~Pa fall below the respective 95\% intervals. The discrepancy at 1073~K persists even though this measurement was used for calibration. We attribute this discrepancy to the inability of ACA to predict oxidation at lower temperatures. The ACA model was developed based on experimental observations that CO dominates over CO$_2$ at high temperatures. At lower surface temperature, gaseous CO can react with the surface to form CO$_2$ \cite{calo1987heterogeneous}. There is no such mechanism in the ACA model, and the model error could lead to the discrepancy.

\section{Conclusions}
\label{sec:conc}
The objective of this work was to infer the uncertain parameters of the air--carbon ablation (ACA) model using carbon mass-flux measurements from flow-reactor experiments. A one-dimensional diffusion--reaction model coupling gas transport and surface kinetics was employed to generate 10,000 synthetic parameter--observation pairs. These data were used to train a conditional flow matching (CFM) algorithm to infer the joint posterior distribution of 17 ACA parameters conditioned on five experimental observations at 2~kPa.

The inferred parameters indicate a reduction in the total active-site density and the pre-exponential factors associated with the dissociative adsorption of molecular oxygen. The resulting changes in the reaction coefficients favor the formation of weakly bound oxygen while suppressing the formation of strongly bound oxygen. The calibrated ACA model captures the experimentally observed non-Arrhenius behavior of carbon mass flux, including the decrease at elevated temperatures. Both withheld experimental observations fall within the 95\% prediction interval. Furthermore, inferred parameters improve predictions for pure molecular oxygen at 33~Pa, a condition outside the training dataset. Discrepancies at lower temperatures warrant further investigation.

The proposed framework provides a systematic approach to calibrating gas--surface chemistry models while quantifying parameter and predictive uncertainties. As additional experimental measurements are made available that involve atomic oxygen, nitrogen, and varying gas compositions, the inference framework can be extended to include the remaining ACA parameters. Incorporating complementary measurements of individual reaction products could further improve the identifiability of the parameters and the predictive capability of the ACA model in a broader range of operating conditions.

\section*{CRediT authorship contribution statement}
VBMR: Conceptualization, Data curation, Formal analysis, Investigation, Methodology, Software, Validation, Visualization, Writing – original draft, Writing – review \& editing.

CB: Data curation, Formal analysis, Investigation, Software, Writing – review \& editing.

AN: Conceptualization, Funding acquisition, Investigation, Supervision, Writing – review \& editing.

SJP: Conceptualization, Funding acquisition, Investigation, Project administration, Resources, Supervision, Writing – original draft, Writing – review \& editing.

AAO: Conceptualization, Formal analysis, Funding acquisition, Investigation, Methodology, Project administration, Resources, Supervision, Validation, Writing – original draft, Writing – review \& editing.

\section*{Declaration of competing interest}
The authors declare that they have no known competing financial interests or personal relationships that could have appeared to influence the work reported in this paper.

\section*{Acknowledgements}
The authors acknowledge support from the Army Research Office (ARO) cooperative agreement W911NF-25-2-0183. The authors also acknowledge the Center for Advanced Research Computing (CARC) at the University of Southern California for providing computing resources that have contributed to the research results reported in this work.

\section*{Data and code availability}
Data and conditional flow matching training scripts will be made available on request.

\section*{Declaration of generative AI and AI-assisted technologies
in the manuscript preparation process}
The authors used OpenAI (GPT-6.2 Sol/GPT-6.3 Astra, high effort setting) to assist with drafting and revising manuscript text and preparing scripts for figure design and formatting. The authors directed the work, reviewed the resulting text and figures, and take responsibility for the final manuscript.

\clearpage
\bibliographystyle{elsarticle-num}
\begingroup
\raggedright
\bibliography{references}
\endgroup
\end{document}